\documentclass[aps, 12pt, nofootinbib, showpacs]{revtex4-1}

\usepackage[english]{babel}
\usepackage{amsmath}
\usepackage{amssymb}
\usepackage{amsbsy}
\usepackage{amstext}
\usepackage{graphicx}
\usepackage{bm}
\usepackage{xcolor}
\usepackage{verbatim}
\usepackage[normalem]{ulem}

\newcommand{\be}{\begin{equation}}
\newcommand{\ee}{\end{equation}}
\newcommand{\dpa}{\partial}
\newcommand{\Pp}{{\bf p}}
\newcommand{\Rr}{{\bf r}}
\newcommand{\Nn}{{\bf n}}
\newcommand{\dd}{\mathrm d}
\newcommand{\rr}{\bm{\mathcal R}_{r}}
\newcommand{\rp}{\bm{\mathcal R}_{p}}
\newcommand{\hint}{h_{6}^{\mathrm{int}}}
\newcommand{\loc}{\mathrm{loc}}
\newcommand{\tail}{\mathrm{tail}}
\newcommand{\sym}{\mathrm{sym}}
\definecolor{GAink}{HTML}{AC176A}
\definecolor{EqInk}{HTML}{155478}
\definecolor{RefInk}{HTML}{006759}
\definecolor{WebInk}{HTML}{535389}
\usepackage[unicode,colorlinks=true,linkcolor=EqInk,citecolor=RefInk,
 urlcolor=WebInk,breaklinks=true,bookmarksopen=true,pdfencoding=auto,
 pdftitle={Gravitational two-body dynamics at sixth post-Newtonian order},
 pdfauthor={Gabriel Luz Almeida and Stefano Foffa}]{hyperref}
\ifdefined\CleanCopy

  \renewcommand{\sout}[1]{\ignorespaces}
\else

\fi
\begin{document}

\title{Gravitational two-body dynamics at sixth post-Newtonian order}

\author{Gabriel Luz Almeida}
\email{galmeida@seu.edu.cn}
\affiliation{School of Physics \& Shing-Tung Yau Center,
Southeast University, Nanjing 210096, China}

\author{Stefano Foffa}
\email{stefano.foffa@unige.ch}
\affiliation{D\'epartement de Physique Th\'eorique
and Gravitational Wave Science Center,
Universit\'e de Gen\`eve, CH-1211 Geneva, Switzerland}

\begin{abstract}
We compute the sixth post-Newtonian (6PN) potential for two non-spinning
black holes and derive their equations of motion. For a fixed conservative prescription, we obtain the binding energy and both orbit-averaged
redshifts as functions of the orbital frequencies, and the periastron advance for nearly circular orbits. We confirm the first-order self-force
redshift and predict the second- and third-order terms through $e^{20}$ in eccentricity. We recover the total 6PN scattering angle through fifth
post-Minkowskian order and predict its nonlinear mass-ratio terms at
sixth and seventh orders.
\end{abstract}

\maketitle
\linespread{1.19}\selectfont
\setlength{\jot}{2pt}

\section{Introduction}
\label{sec:intro}

Accurate gravitational wave (GW) templates for compact binaries require
a precise description of their orbital dynamics. Even a small error in
the orbital frequency can lead to appreciable dephasing over many cycles.
This is of particular relevance for future detectors, given the long inspirals
observable by LISA~\cite{LISA:2022kgy} and the high signal-to-noise ratios
expected at the Einstein Telescope~\cite{ET:2019dnz} and Cosmic
Explorer~\cite{Reitze:2019iox}.

Considerable progress has recently been made in the analytical solution of
the two-body problem in General Relativity. Within the post-Minkowskian (PM)
expansion the total scattering angle of two non-spinning black holes has been
computed to fifth order in Newton's constant $G$, retaining the full velocity
dependence~\cite{Bern:2026ygf}. The self-force (SF) expansion in the mass
ratio has reached second order for quasi-circular
inspirals~\cite{Wardell:2021fyy,Leather:2026zhl}. First-order SF calculations
have also yielded high-order post-Newtonian (PN) and PM results for bound
and unbound motion~\cite{Munna:2022gio,Kavanagh:2026ivj,Maggio:2026tjs}.

For the inspiral of comparable-mass binaries the PN expansion remains of
particular phenomenological relevance. The GW phasing for non-spinning
binaries on quasi-circular orbits is known through 4.5PN~\cite{Blanchet:2023bwj},
and the last two undetermined coefficients of the 5PN effective-one-body
Hamiltonian have recently been fixed~\cite{Porto:2026fsd}. At 6PN, much of
the conservative dynamics has been determined by combining the three
expansions~\cite{Bini:2020nsb,Bini:2020hmy}.

For a direct 6PN calculation we use nonrelativistic general
relativity (NRGR)~\cite{Goldberger:2004jt}. This effective field theory exploits the separation between the orbital
scale $r$ and the radiation wavelength $r/v$, in units where $c=1$, with $v$ the relative speed. One integrates out the potential modes at the orbital scale,
keeping the radiation modes as dynamical degrees of freedom. By the virial
relation $v^2\sim GM/r$, the 6PN potential contains seven sectors, from
$O(Gv^{12})$ to $O(G^7)$. Direct NRGR calculations have covered the terms
through $O(G^4)$~\cite{Blumlein:2020znm,Blumlein:2021txj} and the static
$O(G^7)$ term~\cite{Brunello:2025gpf}. The $O(G^5)$ contribution of
potential modes to the radial action is also known from scattering
amplitudes~\cite{Bern:2025wyd}.

In this Letter we compute all seven sectors of the 6PN potential for non-spinning point masses in NRGR, including the previously missing
$O(G^5v^4)$ and $O(G^6v^2)$. Combining our result with the far-zone
contributions reported in Ref.~\cite{Brunello:2026mkv}, we obtain the equations of
motion presented in Sec.~\ref{sec:eom}, from which we derive the
observables of Sec.~\ref{sec:predictions}.

For the conservative dynamics specified below, we give the 6PN binding
energy and both orbit-averaged redshifts of eccentric binaries as functions
of the two fundamental frequencies, and the periastron advance in the limit
of small eccentricity. For hyperbolic encounters we predict the terms
quadratic and cubic in the symmetric mass ratio in the total 6PN scattering
angle at 6PM and 7PM. Finally, we determine the Tutti Frutti effective-one-body coefficients
$q_{45}^{\nu^2}$ and $\bar d_6^{\nu^2}$ from the 5PM scattering angle of
Ref.~\cite{Brunello:2026mkv} and our 6PM calculation, respectively.

\section{Equations of motion}
\label{sec:eom}

We complete the relative dynamics of two non-spinning point masses through 6PN by determining the remaining conservative contributions at this order.
To achieve this, we match our near-zone potential to the far-zone
contributions of Ref.~\cite{Brunello:2026mkv} in the source rest
frame adopted therein.
In isotropic centre-of-mass coordinates, the resulting equations
of motion read
\be
 \begin{pmatrix}\dot{\Rr}\\ \dot{\Pp}\end{pmatrix}
 =
 \begin{pmatrix}
    \delta\mathcal H/\delta\Pp(t)\\
   -\delta\mathcal H/\delta\Rr(t)
 \end{pmatrix}
 +\begin{pmatrix}\rr^{\mathbb Z}\\ \rp^{\mathbb Z}\end{pmatrix}
 +\sum_{n=2}^{5}\begin{pmatrix}
    \mathbf F_r^{n+1/2}\\
    \mathbf F_p^{n+1/2}
 \end{pmatrix}.
 \label{eq:motion}
\ee
Here $\Rr$ is the relative separation and $\Pp=\mathbf P/\mu$ the reduced
momentum, with $M=m_1+m_2$, $\mu=m_1m_2/M$ and $\nu=\mu/M$.
Lengths and times are in units of $GM$.
For $y=(\Rr,\Pp)$, $r=|\Rr|$, $\Nn=\Rr/r$, $u=1/r$ and $z=\Pp^2$,
the time integral of the reduced binding Hamiltonian reads
\begin{equation}
 \begin{aligned}
 \mathcal H[y]&=\int\dd t\,\sum_{n=0}^{6}h_n(u,z)
      +\sum_{n=4}^{6}\mathcal H_n^{\sym}[y]
      +\mathcal H_{11/2}^{\sym}[y],\\
 h_n&=\sum_{g=0}^{n+1}h_{g,n+1-g}(\nu)\,u^g z^{n+1-g},\qquad
 \mathcal H_{11/2}^{\sym}[y]=\frac{107\pi\nu}{525}
 \int\dd t\,S_{ij}(t)\,|\dpa_t|S_{ij}(t).
 \end{aligned}
 \label{eq:ham}
\end{equation}
In the 5.5PN tail-of-tail term~\cite{Blanchet:2013txa,Damour:2015isa,Bini:2020wpo,Bini:2020hmy}, $S_{ij}$ is the third
time derivative of $r_{\langle i}r_{j\rangle}$ on the Newtonian orbit, with angle brackets on indices denoting the symmetric trace-free projection and $|\dpa_t|$ the operator multiplying a Fourier mode of frequency $\omega$ by $|\omega|$.
The nonlocal time-symmetric mass-monopole tails
$\mathcal H_n^{\sym}$ start at 4PN~\cite{Blanchet:1987wq,Damour:2014jta} and require
at most 2PN orbital information through 6PN~\cite{Foffa:2019eeb,Blanchet:2019rjs,Almeida:2021xwn,Bini:2020hmy,Brunello:2026mkv}.
The mass monopole scatters radiation from both mass and current multipoles.

The local Hamiltonian $h=(H_{\loc}-M)/\mu$ includes
the finite local contributions from the mass-monopole tails, as well as
the conservative parts of the failed tail~\cite{Almeida:2023yia,Henry:2023sdy,Almeida:2026clf}
and of the memory~\cite{Porto:2024cwd}. We extend the prescription
of Ref.~\cite{Porto:2026fsd} to the 6PN interactions of Ref.~\cite{Brunello:2026mkv}.
In this conservative--dissipative split, order reduction and iteration of Eq.~\eqref{eq:motion} generate all terms quadratic in radiation reaction.
This avoids the 7PM matching problem discussed below.

The remaining integer-PN forces have the form
\be
 \begin{aligned}
 \rr^{\mathbb Z}&=\sum_{n=4}^{6}\rr^{\tail,n},\\
 \rp^{\mathbb Z}&=\sum_{n=4}^{6}\rp^{\tail,n}+\rp^5+\rp^6 .
 \end{aligned}
 \label{eq:forces}
\ee
The time-odd  parts of the monopole tails~\cite{Foffa:2011np,Galley:2015kus} enter both equations.
The instantaneous forces $\rp^5$ and $\rp^6$ contain the remaining
failed-tail and memory terms and the terms generated by order reduction
of radiation reaction~\cite{Porto:2024cwd,Porto:2026fsd,Brunello:2026mkv}.
The full retarded force from the composite coupling of Ref.~\cite{Brunello:2026mkv} enters $\rp^6$. We retain the variation
of the Arnowitt--Deser--Misner (ADM) mass in $\mathcal H_n^{\sym}$. Before taking the spatial dimension $d\to3$, we
absorb the additional monopole term in the retarded tail into a
redefinition of time~\cite{Brunello:2026mkv,Porto:2026fsd,FoffaInPrep}.

The three-vectors $\mathbf F_r^{n+1/2}$ and $\mathbf F_p^{n+1/2}$
give the half-integer PN radiation-reaction contributions to $\dot{\Rr}$
and $\dot{\Pp}$, respectively~\cite{Galley:2009px,Galley:2012qs,Leibovich:2023xpg,Blanchet:2024loi}.
We retain $\mathbf F_r^{11/2}$ and $\mathbf F_p^{11/2}$ symbolically, as the dissipative 5.5PN force remains to be assembled in these coordinates from known ingredients~\cite{Brunello:2026mkv,Amalberti:2024jaa,Edison:2023qvg}.
Nevertheless, neither the 4.5PN nor the 5.5PN radiation-reaction terms
affect the 6PN predictions presented here.
Iterating the 2.5PN force first affects the total scattering angle at 5PN order~\cite{Almeida:2022jrv,Porto:2024cwd,Porto:2026fsd}. At 6PN we also need the
1PN correction to this iteration and the mixed 2.5PN and 3.5PN response~\cite{Brunello:2026mkv}. The instantaneous forces in Eq.~\eqref{eq:forces} start at 5PN order.

To our knowledge, this is the first time that the conservative and radiative contributions to the relative dynamics through integer 6PN order have been assembled explicitly in a common set of isotropic phase-space coordinates. Explicit expressions for all the ingredients of Eq.~\eqref{eq:motion}, with the exception of the dissipative 5.5PN terms, are provided in the ancillary files.

The contribution of the seven interactions in $h_6$ to Eq.~\eqref{eq:motion} reads
\begin{equation}
 \hint=\sum_{g=1}^7 C_g(\nu)\,u^g z^{7-g},\qquad
 \begin{pmatrix}\dot{\Rr}\\ \dot{\Pp}\end{pmatrix}_{6,\mathrm{int}}
 =\begin{pmatrix}2\Pp\,\dpa_z\hint\\ u^2\Nn\,\dpa_u\hint\end{pmatrix}.
 \label{eq:interaction}
\end{equation}
The coefficients $C_g=h_{g,7-g}$ include the local contributions from
matching the two zones. Defining
\be
 \mathcal K=\frac83\pi^2\beta(2)+64\beta(4),\qquad
 \beta(s)=\sum_{k=0}^{\infty}\frac{(-1)^k}{(2k+1)^s},
 \label{eq:constant}
\ee
we find
\allowdisplaybreaks
\begin{align}
 C_1 &= \frac{273}{1024}-\frac{819}{256}\nu+\frac{1785}{128}\nu^2-\frac{105}{4}\nu^3+\frac{75}{4}\nu^4-\frac{3}{2}\nu^5-\nu^6, \label{eq:c1}\\[3pt]
 C_2 &= \frac{441}{256}-\frac{9849}{512}\nu+\frac{36129}{512}\nu^2-\frac{10821}{128}\nu^3-\frac{2505}{256}\nu^4+\frac{17175}{512}\nu^5+\frac{693}{512}\nu^6, \label{eq:c2}\\[3pt]
 C_3 &= \frac{2805}{512}-\frac{1947527}{32256}\nu+\frac{3093791}{17920}\nu^2+\frac{5787}{320}\nu^3-\frac{168131}{512}\nu^4-\frac{19425}{256}\nu^5, \label{eq:c3}\\[3pt]
 C_4 &= \frac{2275}{256}-\frac{63566021}{470400}\nu+\frac{642239}{3200}\nu^2+\frac{73107353}{67200}\nu^3+\frac{146987}{192}\nu^4+\frac{1855}{32}\nu^5-\frac{105}{128}\nu^6 \nonumber\\*
     &{}-\pi^2\left(\frac{2337139}{25165824}\nu+\frac{104939}{16384}\nu^2+\frac{25729}{4096}\nu^3+\frac{41}{64}\nu^4\right), \label{eq:c4}\\[3pt]
 C_5 &= \frac{891}{128}-\frac{651184301}{1008000}\nu-\frac{14053241561}{7056000}\nu^2-\frac{10023274463}{3528000}\nu^3-\frac{458303}{768}\nu^4-\frac{1035}{128}\nu^5 \nonumber\\*
     &{}+\pi^2\left(\frac{23929401387}{293601280}\nu+\frac{191617687}{1146880}\nu^2+\frac{79336867}{491520}\nu^3+\frac{2501}{1024}\nu^4\right), \label{eq:c5}\\[3pt]
 C_6 &= \frac{21}{8}-\frac{8736660829}{5953500}\nu-\frac{41136560489063}{43352064000}\nu^2+\frac{9221859191}{1984500}\nu^3+\frac{5023}{32}\nu^4-\frac{143}{32}\nu^5+\frac{7}{32}\nu^6 \nonumber\\*
     &{}+\pi^2\left(\frac{15425463449}{165150720}\nu-\frac{89277291863}{660602880}\nu^2-\frac{14086927}{30720}\nu^3-\frac{369}{128}\nu^4\right) \nonumber\\*
     &{}+\pi^4\left(\frac{45303}{1048576}\nu+\frac{116073}{524288}\nu^2\right) \nonumber\\*
     &{}+\nu^2\left(\frac{234587373}{8388608}\mathcal K-\frac{2521}{32}\pi^2\ln 2-\frac{45363}{64}\zeta(3)\right), \label{eq:c6}\\[3pt]
 C_7 &= -\frac{1}{64}+\frac{197644789921}{95256000}\nu+\frac{26677315039391}{6193152000}\nu^2-\frac{406632047}{283500}\nu^3-\frac{3689}{96}\nu^4+\frac{7}{16}\nu^5 \nonumber\\*
     &{}-\pi^2\left(\frac{5018970821}{28311552}\nu+\frac{116307129811}{283115520}\nu^2-\frac{6875129}{61440}\nu^3-\frac{287}{128}\nu^4\right) \nonumber\\*
     &{}+\pi^4\left(-\frac{5647049}{1048576}\nu+\frac{4947753}{524288}\nu^2\right) \nonumber\\*
     &{}+\nu^2\left(-\frac{436536659}{8388608}\mathcal K+\frac{17053}{96}\pi^2\ln 2+\frac{77237}{64}\zeta(3)\right). \label{eq:c7}
\end{align}
In the test-mass limit $\nu\to0$, all seven coefficients agree with
the expansion of the Schwarzschild Hamiltonian
$(1-u/2)(1+u/2)^{-1}\sqrt{1+z/(1+u/2)^4}-1$ in isotropic coordinates~\cite{Schafer:2024iso}.

\section{Derivation and checks of the new~6PN~Hamiltonian~coefficients}
\label{sec:derivation}

We briefly describe here how we obtain the coefficients $C_g$ in Eq.~\eqref{eq:interaction}.
In $d=3+\epsilon$ spatial dimensions the point-particle and bulk
Lagrangians in harmonic gauge read~\cite{Kol:2010si,Foffa:2011ub}
\begin{subequations}\label{eq:nrgr}
\begin{align}
 L_{\rm pp}&=-\sum_{a=1}^2 m_a
   \sqrt{-g_{\mu\nu}(x_a)\,\dot x_a^\mu\dot x_a^\nu},
   \label{eq:point-particle}\\
 L_{\rm bulk}&=\frac{1}{16\pi G_d}\int\dd^d{\bf x}\,\sqrt{-g}
   \left(R-\frac12\Gamma_\mu\Gamma^\mu\right),
   \label{eq:bulk}
\end{align}
\end{subequations}
where $x_a^0=t$, $G_d=G\ell^\epsilon$ with $\ell$ an arbitrary length scale, and
$\Gamma^\mu=g^{\alpha\beta}\Gamma^\mu_{\alpha\beta}$. Here $R$ is the Ricci scalar and $g$ the metric determinant.
Expanding $L_{\rm pp}$ and $L_{\rm bulk}$ about flat spacetime gives
the Feynman rules for the near-zone diagrams. We evaluate them in dimensional
regularization and Fourier transform to the relative separation,
keeping the trajectories off shell. We made extensive use of ChatGPT and Codex (OpenAI) to assist with the development and execution of symbolic codes for the evaluation of the near-zone Feynman diagrams and the associated consistency checks.

Including the kinetic terms, the near-zone Lagrangian required at 6PN reads
\be
\label{eq:laurent}
 \left.L_{\rm NZ}\right|_{\rm req}
 =\sum_{n=0}^6
   \sum_{k=-\lfloor n/3\rfloor}^{\lfloor(6-n)/3\rfloor}
   \epsilon^k L_{n,k}\,.
\ee
Here $n$ denotes the PN order. Since simple and double poles first
occur at 3PN and 6PN, respectively, their removal requires $L_{n,1}$
through 3PN and $L_{0,2}$. We verify off shell, with a common dimensional regulator, that a Lorentz boost
changes $L_{\rm NZ}$ by a total time derivative at each PN order and
for each power of $G$ and $\epsilon$ separately.

To pass to the centre-of-mass frame, we set the total momentum to zero in $d$ dimensions. Matching to the time-symmetric tails of Ref.~\cite{Brunello:2026mkv} must precede the limit $d\to3$ because the tail poles multiply the $d$-dimensional multipoles and ADM mass, whose
$O(\epsilon)$ terms thus contribute to the finite action.
After combining the two regions and integrating by parts, we complete
the double zeros in the lower-order equations of motion and their time
derivatives. We then remove the remaining poles, linear in the equations
of motion, by shifting the worldlines~\cite{Foffa:2019ren}.
In the finite effective action we isolate the nonlocal tail, choosing twice the harmonic separation as the Hadamard finite-part scale~\cite{Bini:2020hmy}. The local part includes the failed-tail and memory terms specified above. From there we extract the finite local radial action that gives the
local scattering angle at fixed total energy $E$ and reduced angular momentum $j=J/(GM\mu)$ ($J$ denotes angular momentum). 
In isotropic coordinates, we reconstruct the squared reduced momentum as a function of \(E\) and \(u\) from the \(1/j\) expansion of the scattering angle~\cite{Kalin:2019rwq,Dlapa:2024local} and invert this relation to obtain the coefficients \(C_g\) in Eq.~\eqref{eq:interaction}.
{\hypersetup{linkcolor=black}See End Matter, Appendix~\ref{em:inversion}.}

Besides boost invariance, the cancellation of all poles and the
Schwarzschild limit, we have checked agreement with the 6PN potential Hamiltonian of
Ref.~\cite{Blumlein:2021txj} through $O(G^4)$ by comparing the corresponding
scattering angles. 
The static $G^7$ term of the unshifted harmonic potential agrees with Refs.~\cite{Brunello:2025gpf,Liu:2026static,Monteiro:2026static,Liu:2026bpp}.

Including radiation reaction, we recover from Eq.~\eqref{eq:motion}
the 6PN expansion of the total scattering angle through 5PM~\cite{Dlapa:2022lmu,Bern:2026ygf}.
At 6PM and 7PM the terms linear in $\nu$ agree with the sum of the
conservative and dissipative contributions
of Refs.~\cite{Bini:2020nsb,Bini:2020rzn,Kavanagh:2026ivj}.
For bound orbits we reproduce the first-order self-force results for
the circular binding energy and the periastron advance in the limit
of small eccentricity~\cite{Bini:2020hmy}, as well as the orbit-averaged
redshift through order $e^{20}$ in the eccentricity $e$ of the frequency-matched Schwarzschild geodesic~\cite{Munna:2022gio}.
Given the lower-order dynamics and radiation terms, 5PM scattering fixes the five polynomials \(C_1,\ldots,C_5\) in Eq.~\eqref{eq:interaction}, while the eccentric redshift through \(e^{10}\) determines all six coefficients linear in \(\nu\) in \(C_2,\ldots,C_7\).

\section{Predictions}
\label{sec:predictions}

\textit{Bound orbits.}
We express our results in terms of the two frequency variables~\cite{Trestini:2025yyc}
\be
 x=(GM\Omega_\phi)^{2/3},\qquad
 \iota=\frac{3x}{k},\qquad
 k=\frac{\Omega_\phi}{\Omega_r}-1.
 \label{eq:frequencies}
\ee
Here $\Omega_r$ and $\Omega_\phi$ are the radial and mean azimuthal frequencies, and $2\pi k$ is the periastron advance per radial period, while in
the Newtonian limit $\iota$ reduces to $1-e^2$.

To obtain the radial action $J_r(E,J)$ from the full conservative functional in Eq.~\eqref{eq:ham}, we supplement the local Hamiltonian contribution with the orbit-averaged nonlocal time-symmetric tails. The first law of binary
mechanics~\cite{LeTiec:2015kgg,Blanchet:2017rcn} then allows us to
determine the binding energy $E_{\rm bind}=E-M$ and both orbit-averaged redshifts
$\langle z_a\rangle$ as functions of $x$ and $\iota$.
Here $\langle z_a\rangle$ is the ratio of regularized proper time on worldline $a$
to coordinate time over one radial period.

We may also derive these observables by differentiating the Legendre transform
\be
 f(x,\iota,\nu)\equiv
 \frac{E_{\rm bind}-\Omega_r J_r-\Omega_\phi J}{\mu},
 \label{eq:boundLegendre}
\ee
whose 6PN term we give in the Supplemental Material~\cite{SixPNSupplement} with its full
eccentricity dependence. 
{\hypersetup{linkcolor=black}See End Matter, Appendix~\ref{em:legendre}, for the derivation.} 
For the binding energy and both orbit-averaged
redshifts, we compared the two methods through order $(1-\iota)^{10}$
and found exact agreement for arbitrary mass ratio.
Expanding $\langle z_1\rangle$ in $m_1/m_2$ at fixed
$Gm_2\Omega_r$ and $Gm_2\Omega_\phi$, we also obtain the
second- and third-order SF contributions through $e^{20}$,
which we provide in the ancillary files.

For circular orbits, the condition $J_r=0$ determines the periastron
advance $k_{\rm circ}(x)=3x/\iota_{\rm circ}(x)$. We have checked this
result through 6PN using the equivalent condition
$\left.\dpa_\iota f\right|_x=\nobreak 0$. Denoting the 6PN contributions to
$E_{\rm bind}^{\rm circ}/\mu$, $k_{\rm circ}$ and $z_a^{\rm circ}$ by
$x^7\varepsilon_6^{\rm circ}$, $x^6 k_6$ and $x^7 z_{a,6}^{\rm circ}$,
respectively, and writing $\ell_x=\ln(16x)+2\gamma_{\rm E}$, with Euler's constant $\gamma_{\rm E}$, we obtain
\begin{subequations}\label{eq:circularK}
\setlength{\jot}{1pt}
\begin{align}
\varepsilon_6^{\rm circ} &= \frac{264627}{2048}+\nu\bigg(\frac{389727504721}{87091200}-\frac{9118627045}{10616832}\pi^2+\frac{30809603}{1572864}\pi^4 \nonumber\\*
&\hspace{16mm}{}+\frac{983642}{8505}\ell_x-\frac{5245108}{8505}\ln 2+\frac{3564}{7}\ln 3\bigg) \nonumber\\*
&{}+\nu^2\bigg(\frac{473444498213}{53084160}-\frac{50921165251}{84934656}\pi^2-\frac{93020521}{2359296}\pi^4+\frac{1110721073}{12582912}\mathcal K \nonumber\\*
&\hspace{8mm}{}-\frac{175307}{96}\zeta(3)-\frac{457391}{945}\ell_x+\left(\frac{8229122}{2835}-\frac{52195\pi^2}{144}\right)\ln 2-\frac{63261}{28}\ln 3\bigg) \nonumber\\*
&{}+\nu^3\bigg(-\frac{16046779127}{3628800}+\frac{101801645}{221184}\pi^2-\frac{16192}{135}\ell_x-\frac{5242952}{2835}\ln 2+891\ln 3\bigg) \nonumber\\*
&{}+\nu^4\left(\frac{28754891}{746496}-\frac{272855}{248832}\pi^2\right)-\frac{5159}{497664}\nu^5-\frac{2717}{13436928}\nu^6, \label{eq:circularE}\\[3pt]
k_6 &= \frac{168399}{16}+\nu\bigg(\frac{343173600941}{12700800}-\frac{10245894299}{1179648}\pi^2+\frac{7335303}{65536}\pi^4 \nonumber\\*
&\hspace{16mm}{}+\frac{643759}{945}\ell_x+\frac{690062}{63}\ln 2-\frac{1261899}{280}\ln 3\bigg) \nonumber\\*
&{}+\nu^2\bigg(\frac{1694701492859}{8601600}-\frac{17408116957}{1179648}\pi^2-\frac{6609111}{32768}\pi^4+\frac{177088173}{524288}\mathcal K \nonumber\\*
&\hspace{8mm}{}-\frac{49647}{8}\zeta(3)-\frac{43046}{105}\ell_x-\left(\frac{37149748}{945}+\frac{6413\pi^2}{4}\right)\ln 2+\frac{943569}{140}\ln 3\bigg) \nonumber\\*
&{}+\nu^3\bigg(-\frac{349387543}{7560}+\frac{19349017}{4608}\pi^2-\frac{5088}{5}\ell_x+\frac{1979456}{35}\ln 2-\frac{2930337}{280}\ln 3\bigg) \nonumber\\*
&{}+\nu^4\left(\frac{22991}{36}-\frac{1681}{96}\pi^2\right)- \frac{9765625}{4536}\nu(1-3\nu)^2\ln 5, \label{eq:circularAdvance}\\[3pt]
z_{a,6}^{\rm circ} &= -\nu\varepsilon_6^{\rm circ}
 -\frac{3m_b}{11M}\left(1+\frac{m_b-m_a}{M}\nu\dpa_\nu\right)
 \left(1-\frac{2}{11}\dpa_{\ell_x}\right)\varepsilon_6^{\rm circ},\qquad b\ne a.
 \label{eq:circularRedshift}
\end{align}
\end{subequations}

These gauge-invariant results depend on the specific conservative--dissipative split.
For example, comparison with Tutti Frutti (TF)~\cite{Bini:2020hmy,Porto:2026fsd}
already at 5PN gives, in the notation of Eq.~\eqref{eq:circularK},
\begin{equation}
 \varepsilon_5^{\rm circ}-(\varepsilon_5^{\rm circ})_{\rm TF}
 =-\frac{38258}{525}\nu^2,\qquad
 k_5-(k_5)_{\rm TF}=-\frac{852766}{1575}\nu^2 .
 \label{eq:tf-5pn}
\end{equation}
This is not a physical discrepancy: both differences vanish when we assign terms quadratic in radiation reaction according to the TF prescription.

Extending the comparison with TF to 5.5PN, we encounter
a discrepancy of a different nature.
The time-symmetric tail of tail in Eq.~\eqref{eq:ham}
yields a coefficient of $27392/315$ for
$\pi\nu x^{11/2}$ in $-2E_{\rm bind}^{\rm circ}/(\mu x)$,
in agreement with Eq.~(4.7) of Ref.~\cite{Blanchet:2019rjs}.
The first law gives the same value from the
redshift~\cite{Shah:2013uya,Blanchet:2013txa,
Bini:2013rfa,Kavanagh:2015lva}
or $J(x)$ in Eq.~(8.31) of Ref.~\cite{Bini:2020hmy}.
This differs from $178048/1575$ printed in Eq.~(8.33)
of the latter reference.

\pagebreak[3]
\looseness=-1
\textit{Scattering.}
For hyperbolic encounters we solve Eq.~\eqref{eq:motion} for a generic incoming orbit and no incoming radiation, starting from the local scattering angle obtained
in Sec.~\ref{sec:derivation}. We take the nonlocal time-symmetric tail contributions
from Ref.~\cite{Bini:2020rzn} and compute their dissipative counterparts
using linear response~\cite{Bini:2012response}. Including the quadratic response to radiation
reaction, we reproduce the two-radiation contributions of
Ref.~\cite{Brunello:2026mkv} through 6PM and extend them to 7PM,
\begin{equation}
 \left.A_7^{\rm 2R}\right|_{\rm 6PN}
 =p_\infty^5\biggl[\nu^2\left(-\frac{2884205248}{496125}
 +\frac{5029831}{25200}\pi^2\right)
 -\nu^3\left(\frac{7408832}{14175}+\frac{6401}{450}\pi^2\right)\biggr],
 \label{eq:two-radiation}
\end{equation}
where $A_m^{\rm 2R}$ denotes the two-radiation contribution to $A_m$ in the
expansion of the total relative scattering angle
\[
 \frac{\chi}{2}=\sum_{m\geq1}\frac{A_m}{\Gamma^{m-1}j^m},\qquad
 \Gamma=\frac{E_{\rm in}}{M},\qquad j=\frac{J_{\rm in}}{GM\mu},
\]
with $E_{\rm in}$ and $J_{\rm in}$ the incoming centre-of-mass energy and
angular momentum. Letting $\gamma=1+(\Gamma^2-1)/(2\nu)$,
$p_\infty=\sqrt{\gamma^2-1}$ and writing
\begin{equation}
 \left.A_6\right|_{\rm 6PN}=\pi p_\infty^6\sum_{k=0}^3 c_k\nu^k,\qquad
 \left.A_7\right|_{\rm 6PN}=p_\infty^5\sum_{k=0}^3 d_k\nu^k, 
 \label{eq:angle}
\end{equation}
our predictions for the nonlinear terms, with $L=\ln(2p_\infty)$, are
\begin{align}
 c_2 &= \frac{2478461776226101}{138726604800}
 -\frac{6137889160013}{3523215360}\pi^2
 -\frac{1741095}{8388608}\pi^4
 -\frac{3518810595}{134217728}\mathcal K \nonumber\\*
 &{}+\frac{201705}{1024}\zeta(3)
 +\left(\frac{27285}{56}+\frac{37815}{512}\pi^2\right)\ln 2
 -\frac{30655}{336}L, \label{eq:angle62}\\[3pt]
 c_3 &= -\frac{974639}{7200}+\frac{1395}{112}\pi^2,
 \label{eq:angle63}\\[3pt]
 d_2 &= \frac{3912903187029107}{11176704000}
 -\frac{9223413618827}{283852800}\pi^2
 -\frac{5086311}{143360}\pi^4
 -\frac{150696869}{327680}\mathcal K \nonumber\\*
 &{}+\frac{544876567}{69300}\zeta(3)
 +\frac{17944}{15}\pi^2\ln 2-\frac{597824}{1575}L,
 \label{eq:angle72}\\[3pt]
 d_3 &= -\frac{12209048591}{1587600}
 +\frac{1679307647}{2116800}\pi^2
 -\frac{1424896}{11025}\zeta(3)-\frac{2176}{15}L .
 \label{eq:angle73}
\end{align}

\linespread{1.12}\selectfont
\textit{Tutti Frutti.}
We can also determine two of the four 6PN coefficients left open in
the effective-one-body Hamiltonian of Ref.~\cite{Bini:2020nsb}. This comparison
requires a different separation of conservative and dissipative effects.
We use the local Poincar\'e--Bertrand prescription for the conservative
angle~\cite{Porto:2026fsd,Brunello:2026mkv} and the minimal choice of the tail scale function $f$ (unrelated to Eq.~\eqref{eq:boundLegendre}) in
Ref.~\cite{Bini:2020hmy}. With the 5PN constants of Eqs.~(4.48) and (4.49)
of Ref.~\cite{Porto:2026fsd}, we recover the 5PN circular energy and
periastron advance of Eqs.~(8.33) and (8.34) of Ref.~\cite{Bini:2020hmy}.
At 6PN, from the 5PM angle in Eq.~(VI.23) of
Ref.~\cite{Brunello:2026mkv} and our 6PM calculation we obtain, respectively,
\begin{align}
 q_{45}^{\nu^2} &= -\frac{1671323279}{50400}+\frac{413903}{128}\pi^2,
 \label{eq:tfq45}\\[3pt]
 \bar d_6^{\nu^2} &= -\frac{30891757948103}{309657600}
 +\frac{12877982915}{1572864}\pi^2+\frac{348219}{131072}\pi^4
 -\frac{136089}{16}\zeta(3) \nonumber\\*
 &{}+\frac{703762119}{2097152}\mathcal K-\frac{7563}{8}\pi^2\ln 2 .
 \label{eq:tfd6}
\end{align}
At 7PM a direct continuation of this prescription would already require
a term proportional to $u^7/p_\infty^2$ in the 5PN relation between
$\Pp^2$ and the energy, incompatible with a regular local Hamiltonian.
We therefore leave $a_7^{\nu^2}$ and $a_7^{\nu^3}$ open in this
prescription. This ambiguity in the 7PM treatment of terms quadratic in radiation reaction leaves the total scattering angle unchanged.
Both coefficients cancel from the circular combination
$\bigl(k_6-\tfrac{63}{11}\varepsilon_6^{\rm circ}\bigr)_{\rm TF}$
in the normalization of Eq.~\eqref{eq:circularK}, so matching through
6PM suffices to predict it.

\section{Conclusions}
\label{sec:conclusions}

We have computed all seven sectors of the 6PN potential,
from $Gv^{12}$ to $G^7$. Combining our results with the
far-zone contributions of Ref.~\cite{Brunello:2026mkv},
we have obtained the equations of motion,
Eq.~\eqref{eq:motion}, for arbitrary mass ratio.

Our predictions for eccentric binaries and hyperbolic
encounters provide analytical benchmarks for future SF and PM
calculations beyond linear order in the mass ratio.
Furthermore, the circular combination identified in
Sec.~\ref{sec:predictions} allows us to test the TF Hamiltonian
independently of its two remaining undetermined coefficients.

These results have direct implications for the modelling
of compact binary inspirals. For quasi-circular orbits,
the binding energy enters the calculation of the GW phase
through energy balance, while the periastron advance governs
the relative evolution of the radial and azimuthal phases
in the limit of small eccentricity.
Our results thus provide new 6PN constraints on the
conservative dynamics underlying GW templates for
comparable-mass binaries.

\begin{acknowledgments}
We thank Alan M\"{u}ller and Riccardo Sturani for valuable discussions.
S.F. acknowledges support from the SwissMAP National Centre of Competence
in Research. This work was supported in part by Southeast University's
Start-up Research Fund~(RF1028624160).
In carrying out this work, we made extensive use of public versions of Sol and Astra models
from OpenAI, all under the direction of the authors, who
take full responsibility for the results.
\end{acknowledgments}

\par\textit{Data availability---} 
Machine-readable results and four Mathematica notebooks are available as ancillary files.

\linespread{1}\selectfont
\bibliography{ref6PN}

\linespread{1.19}\selectfont
\section*{End Matter}
\appendix

\section{From the local scattering angle to the isotropic Hamiltonian}
\label{em:inversion}

With the local part of the action fixed as in
Sec.~\ref{sec:derivation}, canonical transformations preserving the
asymptotic states leave $\chi_{\loc}(E,J)$ invariant. This lets us
reconstruct an isotropic Hamiltonian from the angle computed in
harmonic coordinates~\cite{Kalin:2019rwq,Dlapa:2024local}. The nonlocal
tail and the additional forces in Eq.~\eqref{eq:motion} enter the
total angle separately.

In isotropic coordinates $z=\Pp^2$ is independent of $j$ at
fixed $E,u$. Write $z(E,u)=\rho^2+\sum_{m\geq1}Z_m(E)u^m$,
where $\rho=p_\infty/\Gamma$ is the asymptotic reduced momentum.
Since $p_r^2=z-j^2u^2$, differentiating the radial action for
one leg of the orbit with respect to $j$ at fixed $E$ gives
\begin{equation}
 \frac{\pi+\chi_{\loc}}{2}
 =j\int_0^{u_{\max}}\frac{\dd u}{\sqrt{z(E,u)-j^2u^2}},
 \label{eq:em-orbit}
\end{equation}
where $u_{\max}$ is the first positive root of $p_r^2=0$.
Before expanding for large $j$, set $w=u/\sqrt{z(E,u)}$ and
$jw=\sin\theta$. This fixes the turning point at $\theta=\pi/2$
and gives
\begin{equation}
 \frac{\chi_{\loc}}{2}
 =\int_0^{\pi/2}\!\left(\frac{\dd\ln u}{\dd\ln w}-1\right)\dd\theta .
 \label{eq:em-turn}
\end{equation}
The subtraction removes the free trajectory, $u=\rho w$.

Denote coefficient extraction by $[u^m]$. Lagrange inversion of
$u=w\sqrt{z(E,u)}$ gives $[w^m]\,\dd\ln u/\dd\ln w=[u^m]z^{m/2}$.
Each power $w^m$ contributes the moment
$I_m=\int_0^{\pi/2}\sin^m\theta\,\dd\theta$ times $j^{-m}$. Thus
\begin{equation}
 \alpha_m\equiv[j^{-m}]\frac{\chi_{\loc}}2
 =I_m[u^m]z^{m/2},\qquad m\geq1 .
 \label{eq:em-inverse}
\end{equation}
The coefficient of $Z_m$ is $mI_m\rho^{m-2}/2$.
The other terms involve only $Z_1,\ldots,Z_{m-1}$. For example,
$\alpha_1=Z_1/(2\rho)$, $\alpha_2=\pi Z_2/4$ and
\begin{equation}
 \alpha_3=\rho Z_3+\frac{Z_1Z_2}{2\rho}
             -\frac{Z_1^3}{24\rho^3}.
 \label{eq:em-third}
\end{equation}
We thus determine $Z_1,\ldots,Z_7$ successively, keeping
$\alpha_m$ through $p_\infty^{12-m}$ at 6PN.

Let $E_{\leq5}$ denote
the local energy through 5PN, including the rest masses. Count $u$
and $z$ as degree one. The degree-seven residual of the energy shell
determines $h_6$ via
\begin{equation}
 h_6(u,z)=-\tfrac12\big[z(E_{\leq5},u)-z\big]_{\rm degree\,7}.
 \label{eq:em-h6}
\end{equation}
Indeed, replacing $E_{\leq5}$ by $E_{\leq5}+\mu h_6$ changes the shell
by $2h_6$ at this order, since $z=2(E-M)/\mu+2u$ at Newtonian
order. Reading off $[u^g z^{7-g}]h_6$ yields the seven $C_g$
in Eq.~\eqref{eq:interaction}.

\section{Bound observables from the Legendre transform}
\label{em:legendre}

For bound motion we restore the time-symmetric hereditary terms.
The first law~\cite{LeTiec:2015kgg,Blanchet:2017rcn} and
Eq.~\eqref{eq:boundLegendre} give
\begin{equation}
 \dd(M+\mu f)=-J_r\,\dd\Omega_r-J\,\dd\Omega_\phi
                +\sum_a\langle z_a\rangle\,\dd m_a .
 \label{eq:em-first}
\end{equation}
At fixed masses the frequency derivatives of $\mu f$ give $-J_r$
and $-J$. A common rescaling of the frequencies leaves $k$ invariant
and scales $x$ and $\iota$ with power $2/3$. Substitution in
Eq.~\eqref{eq:boundLegendre} then gives
\begin{equation}
 \frac{E_{\rm bind}}{\mu}
 =\left[1-\frac23(x\partial_x+\iota\partial_\iota)\right]f .
 \label{eq:em-energy}
\end{equation}
For the redshift of body $a$, vary $m_a$ at fixed $m_b$ and
fixed \emph{physical} frequencies. Both $x$ and $\iota$ then scale
as $M^{2/3}$. Their variation contributes
$\nu(f-E_{\rm bind}/\mu)$ to $\langle z_a\rangle$.
Using $\partial_{m_a}\mu=(m_b/M)^2$ and
$\partial_{m_a}\nu=m_b(m_b-m_a)/M^3$ for the remaining terms, we find
at order $x^7$
\begin{align}
 \varepsilon_6&=-\tfrac13(11+2\partial_{\ell_x}
                  +2\iota\partial_\iota)f_6, \label{eq:em-e6}\\
 z_{a,6}&=\frac{m_b}{M}\left(1+\frac{m_b-m_a}{M}
      \nu\partial_\nu\right)f_6-\nu\varepsilon_6 .
 \label{eq:em-z6}
\end{align}
Here $f_6$, $\varepsilon_6$ and $z_{a,6}$ multiply $x^7$ in $f$,
$E_{\rm bind}/\mu$ and $\langle z_a\rangle$, respectively, as in
Eqs.~(S1)--(S4) of the Supplemental Material~\cite{SixPNSupplement}.

At fixed $x$ and masses, $\Omega_r=\Omega_\phi\iota/(\iota+3x)$
implies
\begin{equation}
 \mu\,\partial_\iota f=-\frac{3x\Omega_\phi}{(\iota+3x)^2}J_r .
 \label{eq:em-circle}
\end{equation}
We solve $\partial_\iota f=0$ for $\iota_{\rm circ}(x)$ using the
full PN series before extracting the 6PN coefficient. Setting
$\iota=1$ in $f_6$ alone would miss lower-order contributions.
On this sequence the term proportional to $J_r$ drops out
of Eq.~\eqref{eq:em-first}. The circular energy therefore satisfies
$3\varepsilon_6^{\rm circ}=-(11+2\partial_{\ell_x})f_6^{\rm circ}$.
Since the logarithm enters linearly, we obtain
\begin{equation}
 f_6^{\rm circ}=-\frac3{11}
 \left(1-\frac2{11}\partial_{\ell_x}\right)\varepsilon_6^{\rm circ}.
 \label{eq:em-circF}
\end{equation}
Inserting this result in the circular redshift relation gives
Eq.~\eqref{eq:circularRedshift}.

At fixed frequencies the first-order shifts of the actions
cancel in $f$. We can thus evaluate the 5.5PN term of Eq.~\eqref{eq:ham} on a Newtonian circle.
In units of $GM$, $S_{ij}S_{ij}=32x^5$ and the only harmonics have
$|\omega|=2x^{3/2}$. Hence
\begin{equation}
 \delta f^{\rm circ}=\frac{6848}{525}\pi\nu x^{13/2},
 \qquad
 \frac{\delta E_{\rm bind}^{\rm circ}}{\mu}
 =-\frac{10}{3}\,\delta f^{\rm circ} .
 \label{eq:em-half}
\end{equation}
Applying $1-\tfrac23 x\,\dd/\dd x$ to $x^{13/2}$
gives the factor $-10/3$ and hence the coefficient $27392/315$
quoted in Sec.~\ref{sec:predictions}.

\begingroup

\pdfbookmark[0]{Supplemental Material}{supplement}
\begin{center}
  {\large\bfseries Supplemental Material\par}
\end{center}

\setcounter{equation}{0}
\renewcommand{\theequation}{S\arabic{equation}}
\renewcommand{\theHequation}{supp.\arabic{equation}}

\setlength{\jot}{2pt}
\setlength{\abovedisplayskip}{5pt}
\setlength{\belowdisplayskip}{5pt}

\noindent\textit{Bound orbits.} The Legendre transform in Eq.~\eqref{eq:boundLegendre} of the main text is
\begin{equation}
 f(x,\iota,\nu)\equiv \frac{E_{\rm bind}-\Omega_r J_r-\Omega_\phi J}{\mu},
 \qquad \left.f\right|_{\rm 6PN}=x^7 f_6(x,\iota,\nu).
 \label{eq:f}
\end{equation}
With $x$ and $\iota$ as in Eq.~\eqref{eq:frequencies} and $\ell_x=\ln(16x)+2\gamma_{\rm E}$, we write
\begin{equation}
 f_6(x,\iota,\nu)=\sum_{k=0}^{12}\frac{a_k(\nu)+b_k(\nu)\,\ell_x}{\iota^{k/2}}
 +\sum_{p=1}^3\nu^p\,\tau_p(\iota).
 \label{eq:suppf}
\end{equation}
Writing the 6PN contributions to $E_{\rm bind}/\mu$ and $\langle z_a\rangle$ as
$x^7\varepsilon_6$ and $x^7 z_{a,6}$, respectively, we obtain from the first law
\begin{align}
 \varepsilon_6&=-\frac13\left(11+2\partial_{\ell_x}
 +2\iota\partial_\iota\right)f_6,
 \label{eq:binding6}\\[3pt]
 z_{a,6}&=\frac{m_b}{M}\left(1+\frac{m_b-m_a}{M}\,\nu\partial_\nu\right)f_6
 -\nu\varepsilon_6,\qquad b\ne a.
 \label{eq:redshift6}
\end{align}
We use $\mathcal K$ as defined in Eq.~\eqref{eq:constant}. All unlisted $b_k$ vanish.

\begingroup
\small
\setlength{\jot}{1pt}
\begin{align*}
a_{0}&=\frac{1855}{6144}+\frac{2739\nu}{2048}-\frac{6655\nu^2}{18432}+\frac{25\nu^3}{1296}+\frac{175\nu^4}{27648}+\frac{455\nu^5}{497664}+\frac{247\nu^6}{4478976},\\[2pt]
a_{1}&=-\frac{1005255}{131072}+\frac{446933\nu}{196608}+\frac{79525\nu^2}{49152}+\frac{39025\nu^3}{73728}+\frac{83125\nu^4}{663552}+\frac{4123\nu^5}{331776},\\[2pt]
a_{2}&=\frac{8229}{256}-\frac{12237\nu}{256}-\frac{75\nu^2}{16}+\frac{865\nu^3}{256}+\frac{369\nu^4}{256}-\frac{\nu^5}{256},\\[2pt]
a_{3}&=\frac{10137735}{131072}-\frac{42229732613\nu}{722534400}-\frac{8360419\pi^2\nu}{50331648}-\frac{905990843\nu^2}{77414400}+\frac{833651\pi^2\nu^2}{2359296}\\[-1pt]
  &\quad {}-\frac{2993381429\nu^3}{116121600}+\frac{437155\pi^2\nu^3}{7077888}-\frac{1111151\nu^4}{1990656}+\frac{17425\pi^2\nu^4}{1327104}+\frac{12325\nu^5}{110592},\\[2pt]
a_{4}&=-\frac{33695}{256}-\frac{300355\nu}{2304}-\frac{52385\pi^2\nu}{12288}+\frac{31769\nu^2}{2304}+\frac{19169\pi^2\nu^2}{6144}\\[-1pt]
  &\quad {}+\frac{221057\nu^3}{3456}-\frac{779\pi^2\nu^3}{768}-\frac{141845\nu^4}{20736}.
\end{align*}

\newpage
\begin{align*}
a_{5}&=\frac{5053545}{65536}+\frac{6001878860483\nu}{3251404800}-\frac{2507574613\pi^2\nu}{12582912}-\frac{135909\pi^4\nu}{8388608}\\[-1pt]
  &\quad {}+\frac{7717917739501\nu^2}{3303014400}-\frac{2420739139\pi^2\nu^2}{50331648}-\frac{1045957\pi^4\nu^2}{4194304}\\[-1pt]
  &\quad {}+\frac{7563\pi^2\nu^2\ln 2}{256}+\frac{136089\zeta(3)\nu^2}{512}-\frac{703762119\mathcal K\nu^2}{67108864}\\[-1pt]
  &\quad {}+\frac{447871883\nu^3}{3870720}+\frac{6710381\pi^2\nu^3}{98304}+\frac{11767\pi^4\nu^3}{262144}\\[-1pt]
  &\quad {}+\frac{134675\nu^4}{12288}-\frac{1435\pi^2\nu^4}{2048}+\frac{2475\nu^5}{2048},\\[2pt]
a_{6}&=\frac{34841}{192}+\frac{47593\nu}{96}+\frac{74335\pi^2\nu}{4096}+\frac{1646203\nu^2}{8640}-\frac{433103\pi^2\nu^2}{18432}+\frac{1681\pi^4\nu^2}{24576}\\[-1pt]
  &\quad {}-\frac{45347\nu^3}{648}+\frac{943\pi^2\nu^3}{256}-\frac{45\nu^4}{16},\\[2pt]
a_{7}&=-\frac{25231533}{65536}-\frac{20614687247111\nu}{1083801600}+\frac{170941903013\pi^2\nu}{75497472}-\frac{81987555\pi^4\nu}{8388608}\\[-1pt]
  &\quad {}-\frac{453385497753263\nu^2}{9909043200}+\frac{46525408025\pi^2\nu^2}{16777216}+\frac{99173361\pi^4\nu^2}{4194304}\\[-1pt]
  &\quad {}-\frac{65995\pi^2\nu^2\ln 2}{256}-\frac{1563225\zeta(3)\nu^2}{512}+\frac{7527192495\mathcal K\nu^2}{67108864}\\[-1pt]
  &\quad {}-\frac{4733257561\nu^3}{3870720}-\frac{314761283\pi^2\nu^3}{1179648}-\frac{361415\pi^4\nu^3}{262144}\\[-1pt]
  &\quad {}+\frac{3109835\nu^4}{36864}-\frac{136735\pi^2\nu^4}{24576}+\frac{14875\nu^5}{2048},\\[2pt]
a_{8}&=\frac{2025}{16}-\frac{2025\nu}{16}-\frac{135\nu^2}{16},\\[2pt]
a_{9}&=\frac{64834005}{131072}+\frac{11175403362959\nu}{309657600}-\frac{500171983037\pi^2\nu}{113246208}+\frac{387365405\pi^4\nu}{8388608}\\[-1pt]
  &\quad {}+\frac{1003762124544209\nu^2}{9909043200}-\frac{2297538157789\pi^2\nu^2}{452984832}-\frac{1228093505\pi^4\nu^2}{12582912}\\[-1pt]
  &\quad {}+\frac{129815\pi^2\nu^2\ln 2}{768}+\frac{2531935\zeta(3)\nu^2}{512}-\frac{10495224145\mathcal K\nu^2}{67108864}\\[-1pt]
  &\quad {}+\frac{86014500707\nu^3}{5529600}-\frac{16942547\pi^2\nu^3}{12288}+\frac{1050625\pi^4\nu^3}{262144}\\[-1pt]
  &\quad {}+\frac{2995945\nu^4}{8192}-\frac{37515\pi^2\nu^4}{2048}+\frac{96255\nu^5}{4096},\\[2pt]
a_{10}&=-910+\frac{182\nu}{3},\\[2pt]
a_{11}&=\frac{110567091}{131072}-\frac{268462097053\nu}{12386304}+\frac{79399682717\pi^2\nu}{50331648}-\frac{350055909\pi^4\nu}{8388608}\\[-1pt]
  &\quad {}-\frac{112380189921317\nu^2}{1981808640}+\frac{365174594551\pi^2\nu^2}{150994944}+\frac{648027181\pi^4\nu^2}{12582912}\\[-1pt]
  &\quad {}+\frac{40467\pi^2\nu^2\ln 2}{256}-\frac{849807\zeta(3)\nu^2}{512}+\frac{2056199481\mathcal K\nu^2}{67108864}\\[-1pt]
  &\quad {}-\frac{18734357723\nu^3}{860160}+\frac{1714300207\pi^2\nu^3}{786432}+\frac{2311375\pi^4\nu^3}{262144}\\[-1pt]
  &\quad {}+\frac{5631935\nu^4}{8192}-\frac{295815\pi^2\nu^4}{16384}+\frac{131979\nu^5}{4096},\\[2pt]
a_{12}&=-\frac{1309}{3}.
\end{align*}

\newpage
\begin{align*}
b_{3}&=\frac{148909\nu}{8064}-\frac{8713\nu^2}{5040}+\frac{37\nu^3}{864},\\[2pt]
b_{4}&=\frac{74\nu}{3}-\frac{148\nu^2}{15},\\[2pt]
b_{5}&=-\frac{2145781\nu}{10080}-\frac{391123\nu^2}{1680}+\frac{1517\pi^2\nu^2}{1280}-\frac{2437\nu^3}{120},\\[2pt]
b_{6}&=-122\nu+\frac{244\nu^2}{5},\\[2pt]
b_{7}&=\frac{49183667\nu}{60480}+\frac{13252639\nu^2}{5040}-\frac{6519\pi^2\nu^2}{256}+\frac{341\nu^3}{16},\\[2pt]
b_{9}&=-\frac{51894953\nu}{12960}-\frac{556993\nu^2}{80}+\frac{99425\pi^2\nu^2}{768}+\frac{1493\nu^3}{8},\\[2pt]
b_{11}&=\frac{267725837\nu}{40320}+\frac{1440583\nu^2}{360}-\frac{121975\pi^2\nu^2}{768}+\frac{4879\nu^3}{32}.
\end{align*}
\endgroup

For $p=1,2,3$, the tail coefficients are
\begin{equation}
 \begin{aligned}
 \tau_p(\iota)={}&2\big[x^7\nu^{p-1}\big]_{\iota}
 \Bigg\{\frac{M_{\rm ADM}}{M}\sum_A\kappa_A
 \Bigg[\left\langle |S_A|^2\ln(xr_h)\right\rangle
\\
 &\hspace{27mm}{}+\sum_{n,m}' |S_{A,nm}|^2
 \ln\left|\frac{\omega_{nm}}{2\Omega_\phi}\right|\Bigg]\Bigg\},
 \end{aligned}
 \label{eq:tau}
\end{equation}
where, in units $G=M=c=1$,
\begin{equation}
 \begin{gathered}
 S_A(t)\equiv\frac{1}{\mu}\frac{{\rm d}^{\ell+1} A}{{\rm d}t^{\ell+1}}
 =\sum_{n,m\in\mathbb Z}S_{A,nm}\,e^{-i\omega_{nm}t},\qquad
 \omega_{nm}=n\Omega_r+m\Omega_\phi,\\[3pt]
 (\kappa_{I_2},\kappa_{I_3},\kappa_{J_2},\kappa_{I_4},\kappa_{J_3})
 =\left(\frac15,\frac{1}{189},\frac{16}{45},\frac{1}{9072},\frac{1}{84}\right).
 \end{gathered}
 \label{eq:weights}
\end{equation}
Here $I_\ell$ and $J_\ell$ are the full mass and current multipoles and $r_h$ is the harmonic
separation. We average over the local conservative orbit and extract the coefficient
at fixed $\iota$. The primed sum includes both signs of each nonzero frequency.

\endgroup

\end{document}